\documentclass[twocolumn,prb,superscriptaddress,longbibliography]{revtex4-2}

\usepackage{amsmath,amsfonts,amssymb}
\usepackage{graphicx,color}
\usepackage{hyperref}
\usepackage{epstopdf}
\usepackage{float}
\usepackage{multirow}
\usepackage{hhline}
\usepackage{ulem}
\usepackage{mathtools}
\usepackage[caption=false]{subfig}
\usepackage{soul}
\usepackage{nicematrix}
\usepackage{tabularx}
\usepackage{hyperref}
\usepackage{graphicx}
\usepackage{dcolumn}
\usepackage{bm}

\usepackage[utf8]{inputenc} 

\usepackage{multirow}
\usepackage[warn]{mathtext}
\usepackage{amssymb}
\usepackage{makecell}
\usepackage{booktabs}

\usepackage{textcomp} 
\usepackage{indentfirst} 
\usepackage{amsmath} 
\usepackage{graphicx}
\DeclareGraphicsExtensions{.pdf,.png,.jpg}
\usepackage{pgfplots}
\pgfplotsset{compat=1.13}

\usepackage{hyperref}
\hypersetup{
    colorlinks=true,
    linkcolor=blue,
    filecolor=black,      
    urlcolor=blue,
    citecolor= violet
}

\usepackage{algpseudocode}

\usepackage{adjustbox}
\usepackage{tabularx}
\usepackage[braket, qm]{qcircuit}

\usepackage{mathtools}

\usepackage{xcolor}
\definecolor{C0}{HTML}{4C72B0}
\definecolor{C1}{HTML}{DD8452}
\definecolor{C2}{HTML}{55A868}
\definecolor{C3}{HTML}{C44E52}
\usepackage{ulem}



\newcolumntype{Y}{>{\centering\arraybackslash}X}

\makeatletter
\def\@fnsymbol#1{\ensuremath{\ifcase#1\or \dagger\or \ddagger\or
   \mathsection\or \mathparagraph\or \|\or **\or \dagger\dagger
   \or \ddagger\ddagger \else\@ctrerr\fi}}
\makeatother

\begin{document}

\title{Simultaneous CZ Gates on Overlapping Fluxonium Pairs}

\author{Nikolai G. Berezkin}
\email[Corresponding author: ]{berezkin.ng@phystech.edu}
\affiliation{National University of Science and Technology ``MISIS'', 119049 Moscow, Russia}
\affiliation{Russian Quantum Center, 143025 Skolkovo, Moscow, Russia}
\affiliation{Moscow Institute of Physics and Technology, 141701 Dolgoprudny, Russia}

\author{Grigoriy S. Mazhorin}
\affiliation{National University of Science and Technology ``MISIS'', 119049 Moscow, Russia}
\affiliation{Russian Quantum Center, 143025 Skolkovo, Moscow, Russia}

\author{Alena S. Kazmina}
\affiliation{National University of Science and Technology ``MISIS'', 119049 Moscow, Russia}
\affiliation{Russian Quantum Center, 143025 Skolkovo, Moscow, Russia}

\author{Andrei~V.~Sabluk}
\affiliation{National University of Science and Technology ``MISIS'', 119049 Moscow, Russia}

\author{Arina~V.~Zotova}
\affiliation{National University of Science and Technology ``MISIS'', 119049 Moscow, Russia}
\affiliation{Russian Quantum Center, 143025 Skolkovo, Moscow, Russia}
\affiliation{Moscow Institute of Physics and Technology, 141701 Dolgoprudny, Russia}

\author{Artyom~M.~Polyanskiy}
\affiliation{National University of Science and Technology ``MISIS'', 119049 Moscow, Russia}
\affiliation{Russian Quantum Center, 143025 Skolkovo, Moscow, Russia}
\affiliation{Moscow Institute of Physics and Technology, 141701 Dolgoprudny, Russia}

\author{Nikolay~N.~Abramov}
\affiliation{National University of Science and Technology ``MISIS'', 119049 Moscow, Russia}

\author{Mikhail~A.~Tarkhov}
\affiliation{Moscow Institute of Physics and Technology, 141701 Dolgoprudny, Russia}
\affiliation{Institute of Nanotechnology of Microelectronics, Russian Academy of Sciences, Moscow, 119991 Russia}

\author{Alexander~M.~Mumlyakov}
\affiliation{Institute of Nanotechnology of Microelectronics, Russian Academy of Sciences, Moscow, 119991 Russia}

\author{Igor~V.~Trofimov}
\affiliation{Institute of Nanotechnology of Microelectronics, Russian Academy of Sciences, Moscow, 119991 Russia}

\author{Elizaveta~A.~Krivko}
\affiliation{Moscow Institute of Physics and Technology, 141701 Dolgoprudny, Russia}
\affiliation{Institute of Nanotechnology of Microelectronics, Russian Academy of Sciences, Moscow, 119991 Russia}

\author{Nikita~Yu.~Rudenko}
\affiliation{National University of Science and Technology ``MISIS'', 119049 Moscow, Russia}

\author{Maxim~V.~Chichkov}
\affiliation{National University of Science and Technology ``MISIS'', 119049 Moscow, Russia}

\author{Vladimir~I.~Chichkov}
\affiliation{National University of Science and Technology ``MISIS'', 119049 Moscow, Russia}

\author{Ilya~A.~Simakov}
\affiliation{National University of Science and Technology ``MISIS'', 119049 Moscow, Russia}
\affiliation{Russian Quantum Center, 143025 Skolkovo, Moscow, Russia}

\date{\today}

\begin{abstract}

Simultaneous execution of entangling gates on qubit pairs sharing a common qubit is beneficial for quantum algorithms and error-correcting circuits. However, realizing such parallel operations without increasing control complexity or introducing additional coherent errors remains challenging.
Here, we experimentally demonstrate simultaneous controlled-Z (CZ) gates on two qubit pairs sharing a common fluxonium qubit in a fluxonium–transmon–fluxonium (FTF) architecture. The gates are driven by independently calibrated microwave pulses on transmon couplers without additional joint optimization. The simultaneous operation precision reaches the coherence limit at the same $80\,\mathrm{ns}$ pulse duration as the constituent CZ gate and achieves XEB fidelity of $99.07(6)\%$, which is higher than $98.35(8)\%$ obtained for sequential execution, that requires twice longer time. We further analyze control-error mechanisms specific to such simultaneous CZ gates and identify conditions under which their advantage persists despite of the reduced spectral selectivity. Our results demonstrate a low-overhead approach to parallelizing CZ gates on overlapping qubit pairs in  FTF processors.
\end{abstract}


\maketitle

\begin{figure*}
    \centering
    \includegraphics[width=0.99\textwidth]{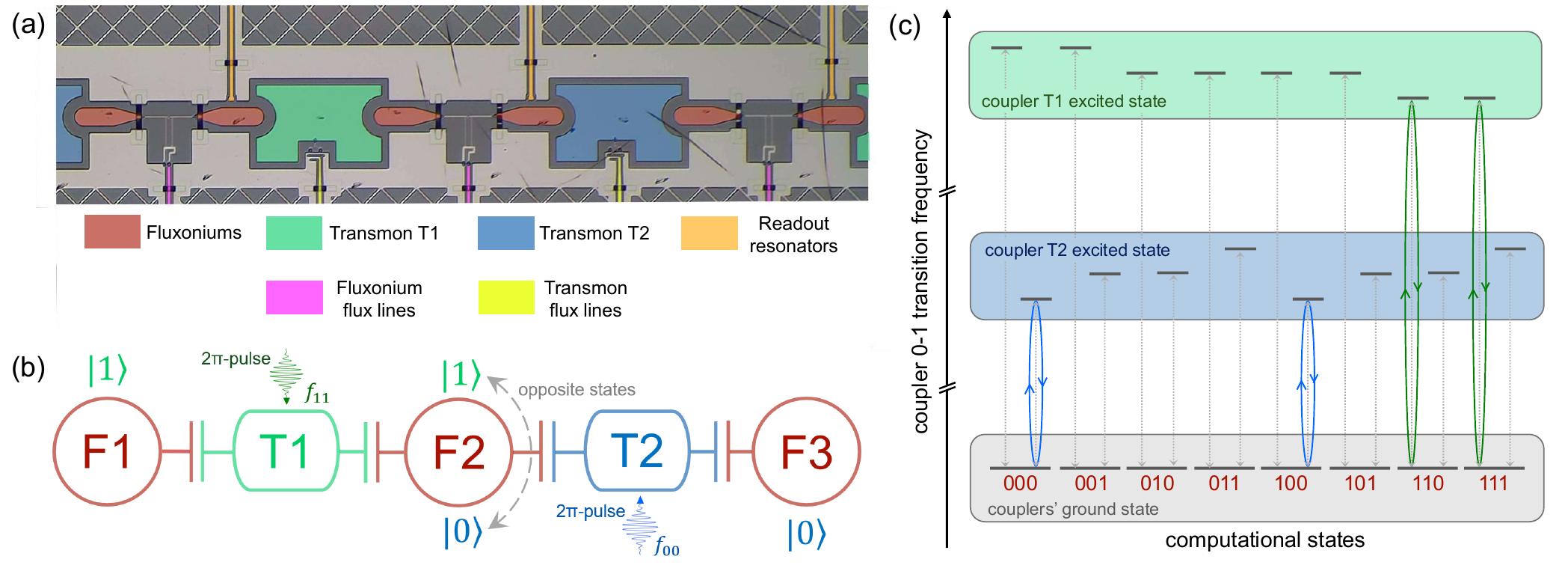}
    \caption{Device and simultaneous CZ gate principle. (a) False-color optical micrograph of the three-fluxonium segment. (b)~Schematic of the F1--T1--F2--T2--F3 segment and the microwave drives used to implement isolated and simultaneous CZ gates. Each isolated CZ gate is implemented by applying a $2\pi$ pulse to T1 at the transition conditioned on $\ket{\text{F1 F2}}=\ket{11}$ (green) or to T2 at the transition conditioned on $\ket{\text{F2 F3}}=\ket{00}$ (blue). The two target transitions are thus conditioned on opposite states of the shared fluxonium F2. Simultaneous CZ gates are implemented by applying both pulses in parallel. (c)~State-dependent transition spectra of T1 and T2. Green and blue arrows indicate the target transitions addressed by the respective drives. For any given computational-basis state of the fluxoniums, at most one coupler undergoes its target transition under simultaneous drive.}
    \label{fig:design}
\end{figure*}

\begin{table}[t]
\centering
\small
\renewcommand{\arraystretch}{1.12}
\setlength{\tabcolsep}{3pt}

\caption{Measured parameters of the FTF processor. The upper block lists the transition frequencies, coherence times, and gate fidelities of the fluxonium qubits and transmon couplers. The middle block shows the state-dependent shifts of the coupler transition frequencies relative to their values in the $\ket{00}$ configuration. The lower block lists the residual $ZZ$ interactions between selected pairs of circuit elements.}
\label{tab:exp_params}

\begin{tabular*}{\linewidth}{@{\extracolsep{\fill}}lccccc@{}}
\toprule
 & \multicolumn{3}{c}{Fluxonium qubits}
 & \multicolumn{2}{c}{Transmon couplers} \\
\cmidrule(lr){2-4}
\cmidrule(lr){5-6}
Parameter & F1 & F2 & F3 & T1 & T2 \\
\midrule
$\omega_{01}/2\pi$ (GHz)
    & 0.314 & 0.315 & 0.317 & 8.081 & 5.613 \\
$T_1$ ($\mu$s)
    & 34 & 29 & 27 & 3.2 & 13 \\
$T_2^{\mathrm{echo}}$ ($\mu$s)
    & 29 & 17 & 12 & 2 & 10 \\
$F_{\mathrm{1Q}}$ (\%)
    & 99.91 & 99.84 & 99.82 & -- & -- \\
$F_{\mathrm{CZ}}$ (\%)
    & -- & -- & -- & 99.40 & 99.55 \\
\bottomrule
\end{tabular*}

\vspace{4pt}

\begin{tabular*}{\linewidth}{@{\extracolsep{\fill}}cccccccc@{}}
\toprule
\multicolumn{8}{c}{State-dependent coupler-frequency shifts (MHz)} \\
\addlinespace[2pt]
\multicolumn{4}{c}{T1 (\ket{\text{F1}\ \text{F2}})}
&
\multicolumn{4}{c}{T2 (\ket{\text{F2}\ \text{F3}})} \\
\cmidrule(lr){1-4}
\cmidrule(lr){5-8}
$\ket{00}$ & $\ket{01}$ & $\ket{10}$ & $\ket{11}$
&
$\ket{00}$ & $\ket{01}$ & $\ket{10}$ & $\ket{11}$ \\
\midrule
0 & $-31$ & $-33$ & $-67$
&
0 & 42 & 39 & 79 \\
\bottomrule
\end{tabular*}

\vspace{4pt}

\begin{tabular*}{\linewidth}{@{\extracolsep{\fill}}ccccc@{}}
\toprule
\multicolumn{5}{c}{Residual $ZZ$ interactions (kHz)} \\
\addlinespace[2pt]
F1--F2 & F2--F3 & F1--F3 & F1--T2 & F3--T1 \\
\midrule
$8.9 \pm 3.0$ & $4.7 \pm 1.9$ & $3.9 \pm 2.4$
& $67 \pm 14$ & $205 \pm 27$ \\
\bottomrule
\end{tabular*}

\end{table}

\section{Introduction}

Parallel execution of entangling gates on disjoint qubit pairs is a standard approach to reducing circuit depth and limiting the accumulation of decoherence~\cite{Arute_2019,kim2023evidence,fan2025calibrating}. However, when the pairs share a common qubit, directly applying independently calibrated control pulses simultaneously does not generally reproduce the product of the corresponding two-qubit gates, as the combined drives can induce additional coherent interactions~\cite{gu2021fast,kim2022high,warren2023extensive}.
The challenge is therefore to implement such parallel gates preserving low control errors and avoiding additional multiqubit calibration.

The ability to execute entangling operations on overlapping qubit pairs within a single circuit layer can reduce circuit depth in several applications. In stabilizer-based quantum error correction~\cite{Shor1995,Terhal2015,krinner2022surface}, such gates could shorten parity-check syndrome measurements and speed up logical-state encoding~\cite{itoko2024parity,Ustun2024,Pecorari2025LowDepthQEC}. 
They can also facilitate preparation of multipartite entangled states, including GHZ states~\cite{Greenberger1990,DiCarlo2010,Neeley2010} and graph states~\cite{Hein2004,Raussendorf2001,Bluvstein2022}, as well as digital quantum simulations of spin models, including the transverse-field Ising model~\cite{Zhu2023PairwiseParallel}.


Several approaches have been explored implementing multiqubit operations through the simultaneous application of two-qubit CZ or iSWAP interactions on overlapping qubit pairs~\cite{gu2021fast,warren2023extensive,huai2024parity}. On IBM transmon processors, simultaneously applied cross-resonance (CR)~\cite{PhysRevB.74.140504,PhysRevB.81.134507,PhysRevA.100.012301} drives on pairs sharing a common target have been experimentally demonstrated for both a three-qubit parity gate~\cite{itoko2024parity}, reducing parity-measurement errors in a heavy-hexagon quantum error-correction code~\cite{PhysRevX.10.011022,PhysRevLett.128.110504,Sundaresan2023}, and parallel $R_{ZX}$ operations on a three-qubit subchain~\cite{pratapsi2024native}. The latter approach was also theoretically extended to multiple control qubits. However, this CR-based approach can not be directly generalized to larger sets of overlapping pairs, as naive parallelization with a common control qubit leads to substantial coherent errors~\cite{pratapsi2024native}.
These limitations motivate exploring architectures in which each two-qubit gate is controlled by its own microwave-addressable coupler, offering an alternative route to parallelizing CZ operations.

Fluxonium-based~\cite{manucharyan2009fluxonium} processors with coupler activated phase gates~\cite{PhysRevLett.108.170401,simakov2023coupler,FTF_MIT} provide a promising platform for parallel execution of entangling gates~\cite{kugut2025interaction}. Experiments have demonstrated high-fidelity CZ gates in isolated two-qubit cells~\cite{FTF_MIT}.
More recently, larger fluxonium processors have been demonstrated, including a linear chain of 22 fluxoniums~\cite{zhan2026scalable} and a two-dimensional five-qubit cell~\cite{schirk2026high}. In parallel, theoretical proposals have explored further scaling through architectures designed to suppress parasitic interactions~\cite{kugut2025interaction,zhao_scalable_2026}.
In particular, Ref.~\cite{kugut2025interaction} proposed a scheme for implementing simultaneous CZ operations with a shared qubit by driving neighboring couplers at transitions conditioned on opposite states (\ket{0} and \ket{1}) of their shared fluxonium.

Here, we experimentally demonstrate  simultaneous CZ gates on overlapping qubit pairs on a three-fluxonium segment of a FTF processor using two microwave pulses calibrated independently for the constituent CZ gates. Our central result is that simultaneous execution reaches the coherence limit at the same pulse duration as an individual CZ gate, consistent with any additional coherent errors being below our experimental resolution. At a pulse duration of $80\,\mathrm{ns}$, the simultaneous implementation achieves cross-entropy benchmarking (XEB)~\cite{Foxen_2020} fidelity of $99.07(6)\%$, compared with $98.35(8)\%$ obtained for sequential execution. We further analyze the robustness of this approach to changes in the spectral selectivity of the driven coupler transitions and identify conditions under which simultaneous execution remains advantageous. Our results demonstrate a low-overhead approach to reducing entangling-gate circuit depth in FTF architectures, without need of separate calibration of the combined operations.

\begin{figure*}
    \centering
    \includegraphics[width=0.99\textwidth]{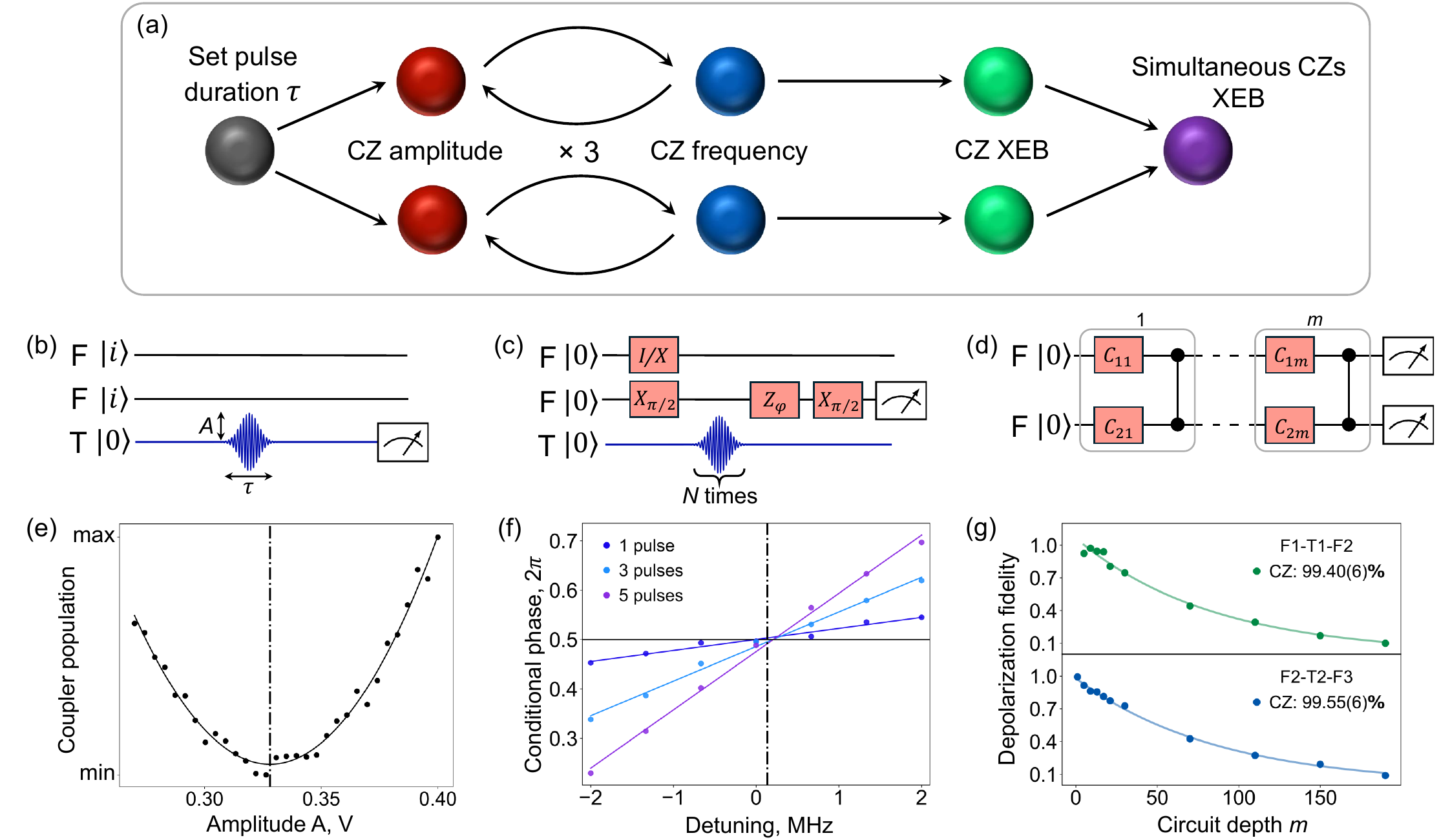}
    \caption{Calibration of simultaneous CZ gates. (a) Graphical illustration of the full simultaneous CZ calibration routine.
    (b) Pulse sequence used for the Rabi-like amplitude calibration. The initial state $\ket{ii}$ is chosen as the target state $\ket{11}$ or $\ket{00}$ for couplers T1 and T2, respectively.
    (c) Pulse sequence used for the Ramsey-like frequency calibration.
    (d) Quantum circuit used for the XEB experiment.
    (e) Measured coupler excited-state population as a function of the drive amplitude.
    (f) Measured conditional phase as a function of the drive detuning from the target transition frequency. The horizontal and vertical lines indicate the target phase of $\pi$ and the calibrated detuning, respectively.
    (g) Depolarization fidelities extracted from XEB sequences for two adjacent FTF segments, measured separately.
    }
    \label{calibration}
\end{figure*}

\section{Device and gate principle}

We use a three-fluxonium segment of a linearly connected processor based on the FTF architecture, following the scalable architecture proposed in Ref.~\cite{kugut2025interaction}. 
An optical image of the chip is shown in Fig.~\ref{fig:design}(a).
The segment comprises three differential fluxonium qubits, F1, F2, and F3, and
two transmon couplers, T1 and T2, operating at different
frequencies. Each transmon coupler is capacitively connected to its two neighboring fluxonium qubits. Each fluxonium is capacitively coupled to a dedicated $\lambda/4$ readout resonator. Individual flux lines provide independent flux and microwave control of the fluxoniums and transmons.

The capacitive coupling makes the transmon's $0$--$1$ transition frequency dependent on the computational states of the two neighboring fluxoniums~\cite{simakov2023coupler,FTF_MIT}. The relevant part of the effective interaction Hamiltonian can be phenomenologically described as
\begin{equation}
\frac{\hat{H}_{\mathrm{int}}}{h}
=
\frac{1}{4}
\left(
\chi_A \hat{\sigma}_z^A +
\chi_B \hat{\sigma}_z^B
\right)
\hat{\sigma}_z^C,
\label{eq:hamiltonian}
\end{equation}
where $A$ and $B$ denote the neighboring fluxonium qubits, $C$
denotes the transmon coupler, and $\chi_i$ are the corresponding
dispersive shifts. To implement a CZ gate, a near-resonant $2\pi$ pulse is applied to the coupler's $0$--$1$ transition at the frequency conditioned on the target computational state of the neighboring fluxoniums. The coupler returns to its ground state after the pulse, while a phase of $\pi$ is imparted to the target
computational basis state. Targeting $\ket{11}$ directly implements
a CZ gate, whereas targeting $\ket{00}$ realizes a CZ gate up to
single-qubit $Z$ rotations. In our device, the gate mediated by
T1 targets $\ket{11}$, while that mediated by T2 targets
$\ket{00}$. The device frequencies, coherence times, gate
fidelities, state-dependent coupler transition frequencies and residual longitudinal interactions are summarized in Table~\ref{tab:exp_params}.

The simultaneous CZ scheme
is illustrated in Fig.~\ref{fig:design}(b), and the corresponding
state-dependent transition spectra of T1 and T2 are shown in
Fig.~\ref{fig:design}(c). Two microwave pulses implementing CZ gates on the F1--F2 and F2--F3 pairs are applied simultaneously to transmons T1 and T2, respectively. The target transitions of the two couplers are conditioned on opposite states of their shared fluxonium F2. Consequently, in the ideal gate dynamics, the two couplers are never simultaneously excited within the same computational-basis component. This suppresses the detrimental effect of the direct coupler--coupler $ZZ$ interaction on the fidelity of simultaneous CZ gates. At the same time, the large frequency separation between the two couplers suppresses coherent errors arising from cross-driving.

\begin{figure}
    \centering
    \includegraphics[width=\linewidth]{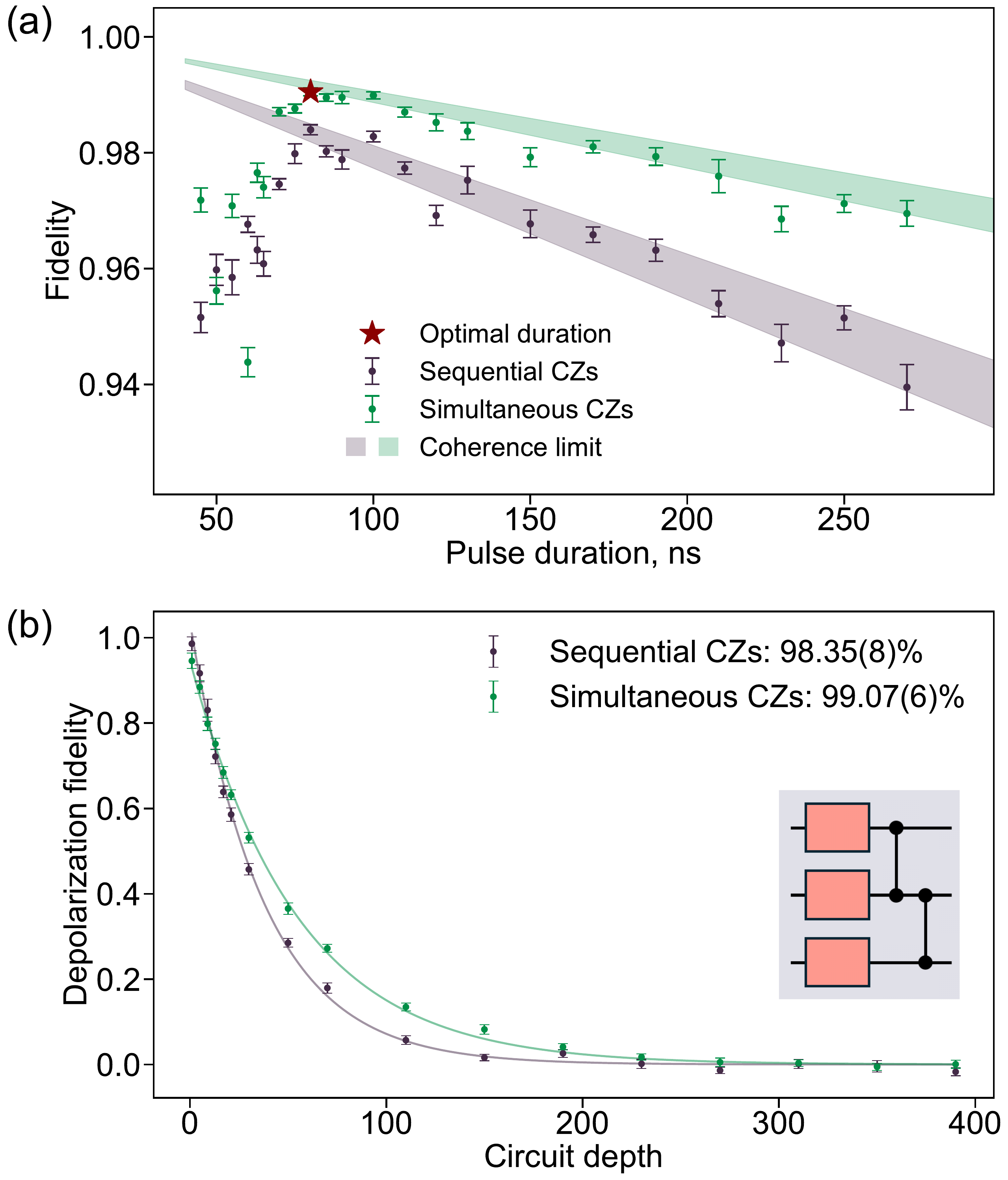}
\caption{Performance of simultaneous CZ gates.
(a) XEB fidelities for simultaneous (blue) and sequential (green) execution of CZ gates on the F1--F2 and F2--F3 pairs as a function of the constituent-pulse duration. The shaded regions indicate the corresponding estimated coherence-limited fidelities, calculated from independently measured $T_1$ and $T_2^\mathrm{echo}$ times.
(b)~XEB fidelities of the optimal simultaneous and sequential CZ implementations.}
    \label{results}
\end{figure}

\section{Experimental results}

We implement CZ operations simultaneously by applying two Gaussian microwave pulses calibrated independently for the constituent gates on the F1--F2 and F2--F3 pairs.
The calibration procedure and representative data are shown in
Fig.~\ref{calibration}. For each chosen pulse duration, the
individual CZ gates are calibrated using a standard two-step
procedure~\cite{FTF_MIT}. First, the pulse amplitude is swept
to identify the $2\pi$ rotation, corresponding to a minimum in
the residual coupler population for the target computational
state after the pulse (Fig.~\ref{calibration}(b,e)). The drive
frequency is then refined using a Ramsey-type measurement of
the conditional phase, with the frequency adjusted to obtain a
phase of $\pi$ (Fig.~\ref{calibration}(c,f)). To improve the
phase resolution, the measurements are performed using sequences
with 1, 3, and 5 repetitions of the pulse. The amplitude and
frequency calibrations are iterated until the extracted parameters
converge. The fidelities of the individual CZ gates are then
characterized using XEB with single-qubit reference sequences~\cite{simakov2026decay} (Fig.~\ref{calibration}(d,g)). 
The single-qubit phase corrections required to obtain a standard CZ gate are determined directly during XEB optimization~\cite{moskalenko2022cz}.
Finally, the calibrated pulses are applied simultaneously without additional joint optimization. 

To evaluate the performance of two simultaneous CZ operation, we compare it with the sequential  realizations of the two gates as a function of the constituent-pulse duration $\tau$ (Fig.~\ref{results}(a)).
Both implementations exhibit a rapid decrease in fidelity for short pulses, followed by an approximately linear decrease at longer durations. The short-pulse regime is dominated by coherent errors associated with reduced
spectral selectivity, as shorter pulses have broader frequency
bandwidths. At longer durations, the fidelity decreases
approximately linearly with the total operation time, indicating
that decoherence becomes the dominant error mechanism.

We compare the measured fidelities with estimates of the coherence limit calculated from independently measured qubit $T_1$ and $T_2^{\mathrm{echo}}$ times. For both implementations, the measured fidelity at the optimal constituent-pulse duration of $\tau=80\,\mathrm{ns}$ is close to the corresponding limit, suggesting that any additional coherent errors due to simultaneous driving are below the resolution of our experiment. At this duration, the simultaneous implementation achieves a fidelity of $99.07(6)\%$, compared with $98.35(8)\%$ for the sequential implementation. The corresponding XEB results at the optimal pulse duration are shown in Fig.~\ref{results}(b). Thus, the two CZ gates can be executed within the duration of a single gate while retaining coherence-limited fidelity.

\section{Discussion}

Parallel gate execution can improve the fidelity of the combined operation by reducing its duration and, consequently, the accumulated decoherence. The key question is whether simultaneous driving introduces additional control errors and, if so, whether their contribution can outweigh the benefit of reduced decoherence.

Generic parallel-control errors, such as microwave crosstalk, are not specific to overlapping pairs and are beyond the scope of the present analysis. Such effects have been experimentally studied for parallel gates on disjoint qubit pairs in a linear FTF processor~\cite{zhao_scalable_2026}. For overlapping pairs, the shared circuit dynamics can give rise to two specific error mechanisms: leakage through multiphoton transitions and reduced selectivity of the target transitions. Both mechanisms originate from changes in the dressed spectrum induced by the excitation of a neighboring coupler. These changes can open additional multiphoton excitation pathways from computational states to noncomputational levels, resulting in leakage. They can also shift unwanted transitions, potentially reducing the selectivity of the applied drives.

In a linear chain, both mechanisms can be avoided through an appropriate choice of device parameters while preserving the suppression of parasitic interactions~\cite{kugut2025interaction}. This is achieved by coupling adjacent transmons to different transitions of their shared fluxonium. Such an arrangement leads to a large frequency separation between the neighboring transmons and keeps their corresponding dressed wave functions localized. Depending on the relative frequency ordering of the fluxonium and transmon transitions involved in the dominant coupling, an unwanted transition can be designed to shift either towards or away from the target transition. Thus, the device parameters can be chosen so that simultaneous driving does not reduce the frequency separation between target and unwanted transitions. The relevant multiphoton leakage channels are also avoided, even in the square-lattice architectures~\cite{kugut2025interaction}.
Consequently, the linear architecture considered here is expected to suppress additional control errors specific to overlapping pairs, consistent with the observed coherence-limited performance.

In the square-lattice architecture, simultaneous driving can still reduce the selectivity of the target transitions. This stems from the larger number of couplers connected to a given fluxonium. As a result, some fluxonium transitions participate in the interactions with multiple neighboring couplers, making it more difficult to choose device parameters that prevent this reduction.

To estimate how much reduction in frequency separation can be tolerated, we consider a simplified model. We assume that the dominant control error of a CZ gate arises from the nearest unwanted transition, initially detuned from the target transition by $\Delta$. We model the effect of simultaneous driving solely as a change in this detuning, $\Delta_{\mathrm{sim}}=\gamma\Delta$, where $\gamma$ characterizes the reduction in frequency separation. In this model, the control-error contribution depends on the dimensionless product $\Delta\tau$, where $\tau$ is the constituent-pulse duration.

Let $\varepsilon_{\mathrm{sim}}$ denote the two-qubit CZ gate error when the same gate is executed simultaneously with a CZ gate on the neighboring pair, and $\varepsilon_{\mathrm{seq}}$ is the corresponding error when the two gates are executed sequentially. In the sequential case, the qubit under consideration undergoes the CZ operation and an additional idle period of duration $\tau$ while the neighboring gate is executed. Within a leading-order additive error model, the total errors for sequential and simultaneous execution are
\begin{equation}
\label{eq:error_seq}
\varepsilon_{\mathrm{seq}}(\tau)
=
\varepsilon_{\mathrm{dec}}(2\tau)+f(\Delta\tau),
\end{equation}
and
\begin{equation}
\label{eq:error_sim}
\varepsilon_{\mathrm{sim}}(\tau)
=
\varepsilon_{\mathrm{dec}}(\tau)+f(\gamma\Delta\tau),
\end{equation}
respectively. Here, $f$ describes the control-error contribution associated with imperfect selectivity, while $\varepsilon_{\mathrm{dec}}(\tau)~=~p\tau$ denotes the incoherent error accumulated over an operation of duration $\tau$, which is assumed to grow linearly with time at a rate $p$.

We define a critical value $\gamma_{\mathrm{crit}}$ at which the total errors of sequential and simultaneous implementations are equal. If the simultaneous pulse duration is increased to $\tau/\gamma$, the control-error contribution becomes equal to that of an individual constituent CZ gate with pulse duration $\tau$. The incoherent error is then equal for the both implementations at $\gamma_{\mathrm{crit}}=0.5$. Thus, simultaneous execution is advantageous for $\gamma>0.5$. This estimate implicitly assumes full recalibration of the simultaneous gate to compensate for the reduced frequency separation, including adjustments to the pulse duration, drive frequency, and amplitude.

\begin{figure}
    \centering
    \includegraphics[width=\linewidth]{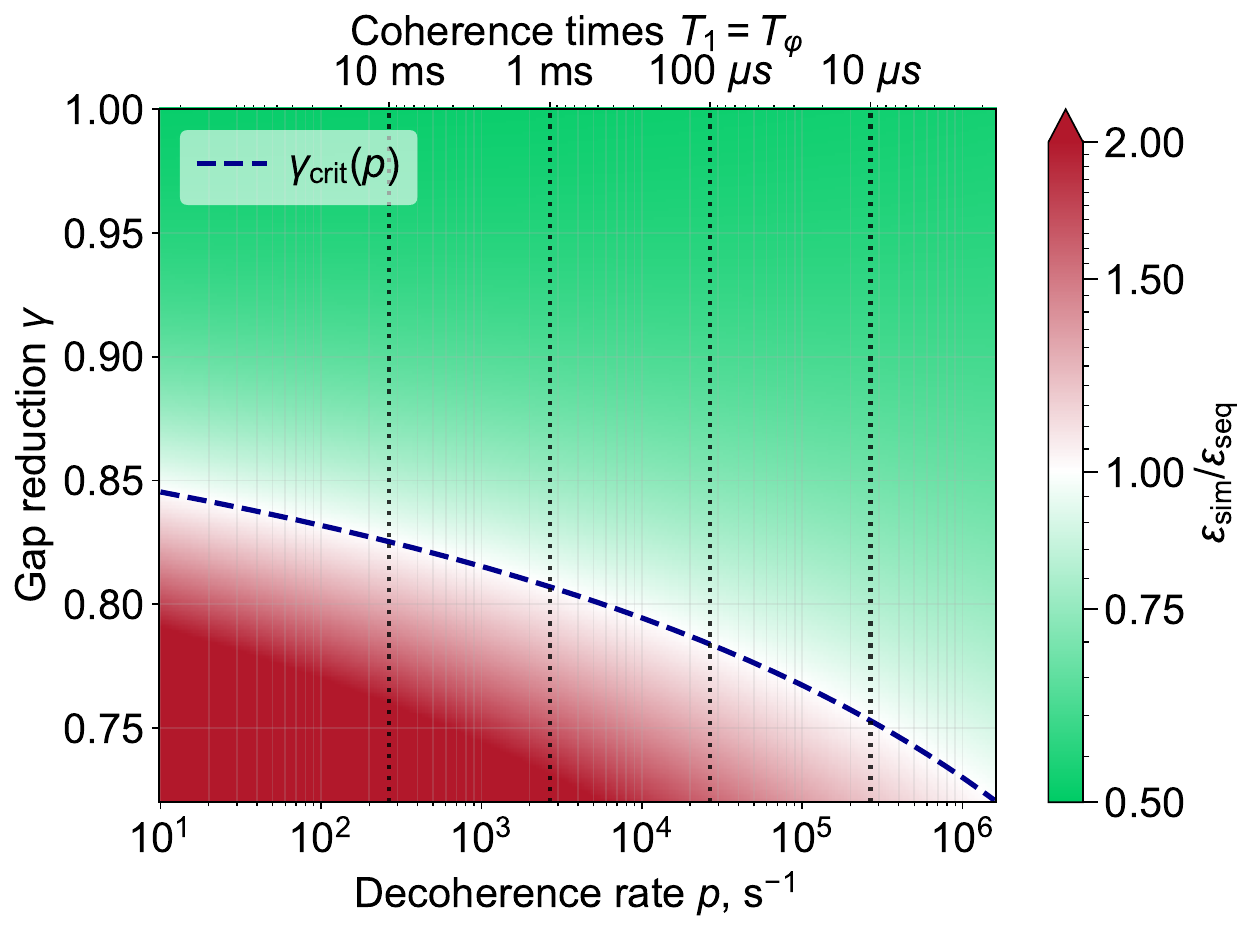}
\caption{The error ratio $\varepsilon_{\mathrm{sim}}/\varepsilon_{\mathrm{seq}}$ as a function of the decoherence rate $p$ and the gap reduction $\gamma$.
The line $\gamma_{\mathrm{crit}}(p)$ separates the regions where simultaneous execution is advantageous ($\varepsilon_{\mathrm{sim}}/\varepsilon_{\mathrm{seq}} < 1$) and disadvantageous ($\varepsilon_{\mathrm{sim}}/\varepsilon_{\mathrm{seq}} > 1$)  compared with sequential execution. The numerical calculation is performed for a spectral gap $\Delta = 100\,\text{MHz}$ and a Gaussian pulse with standard deviation $\sigma = 0.2\tau$, where $\tau$ is the pulse duration.}
    \label{gamma_crit}
\end{figure}

Without recalibration, $\gamma_{\mathrm{crit}}$ depends on the pulse shape and the decoherence strength. We numerically evaluate $\gamma_{\mathrm{crit}}$ as a function of the decoherence strength for a Gaussian pulse similar to the one used in our experiment. The resulting dependence is shown in Fig \ref{gamma_crit}. For $T_1=T_\varphi=1\,\mathrm{ms}$, we obtain $\gamma_{\mathrm{crit}} \approx 0.81$. Although the advantage of simultaneous execution without recalibration also depends on the specific device parameters and control-pulse shape, the results of our calculation provide the qualitative picture for the tolerance to reduced spectral selectivity in larger processors with more complex connectivity.

\section{Conclusion}

We have experimentally demonstrated the simultaneous execution of two native CZ gates on overlapping qubit pairs in a three-fluxonium segment of an FTF processor, using independently calibrated microwave pulses without additional joint optimization. The simultaneous operation fidelity reaches the coherence limit at the same pulse duration as an individual CZ gate, consistent with any additional coherent errors being below our experimental resolution. At a constituent-pulse duration of \(80\,\mathrm{ns}\), simultaneous execution achieves an XEB fidelity of \(99.07(6)\%\), compared with \(98.35(8)\%\) obtained for sequential execution. This improvement is achieved due to the twofold reduction in total operation time, which reduces accumulated decoherence. We identify potential additional control-error mechanisms specific to the simultaneous execution of overlapping CZ gates that can be suppressed through an appropriate choice of device parameters in a linear FTF architecture. For more complex connectivity, we establish conditions under which such gate implementation remains advantageous despite reduced spectral selectivity, both with and without pulse recalibration. These results demonstrate a low-overhead approach to parallelizing native CZ gates with shared qubits, reducing circuit depth in quantum algorithms and error-correction schemes.

\section*{Acknowledgments}
The authors acknowledge Alexey Ustinov for helpful discussions and comments on the manuscript.
The work was supported by Rosatom in the framework of the Roadmap for Quantum computing (Contract No. 868/1726-D dated September 22, 2025) and by the Ministry of Science and Higher Education of the Russian Federation in the framework of the Program of Strategic Academic Leadership “Priority 2030” (MISIS Strategic Technology Project Quantum Internet).
N.G.B. and G.S.M. also thank the support of the Russian Science Foundation (Grant No. 26-72-00078).

\appendix

\begin{figure*}
    \centering
    \includegraphics[width=0.99\textwidth]{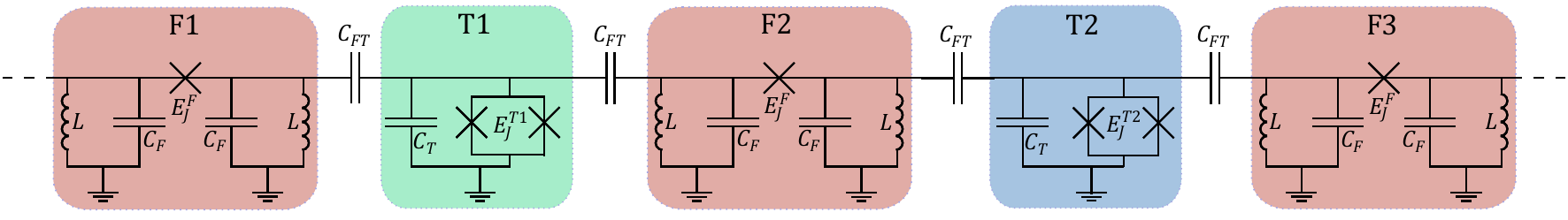}
    \caption{Equivalent electrical circuit of the F1--T1--F2--T2--F3 segment.}
    \label{fig:sch}
\end{figure*}
\section{Device parameters}
\begin{figure*}
    \centering
    \includegraphics[width=0.99\textwidth]{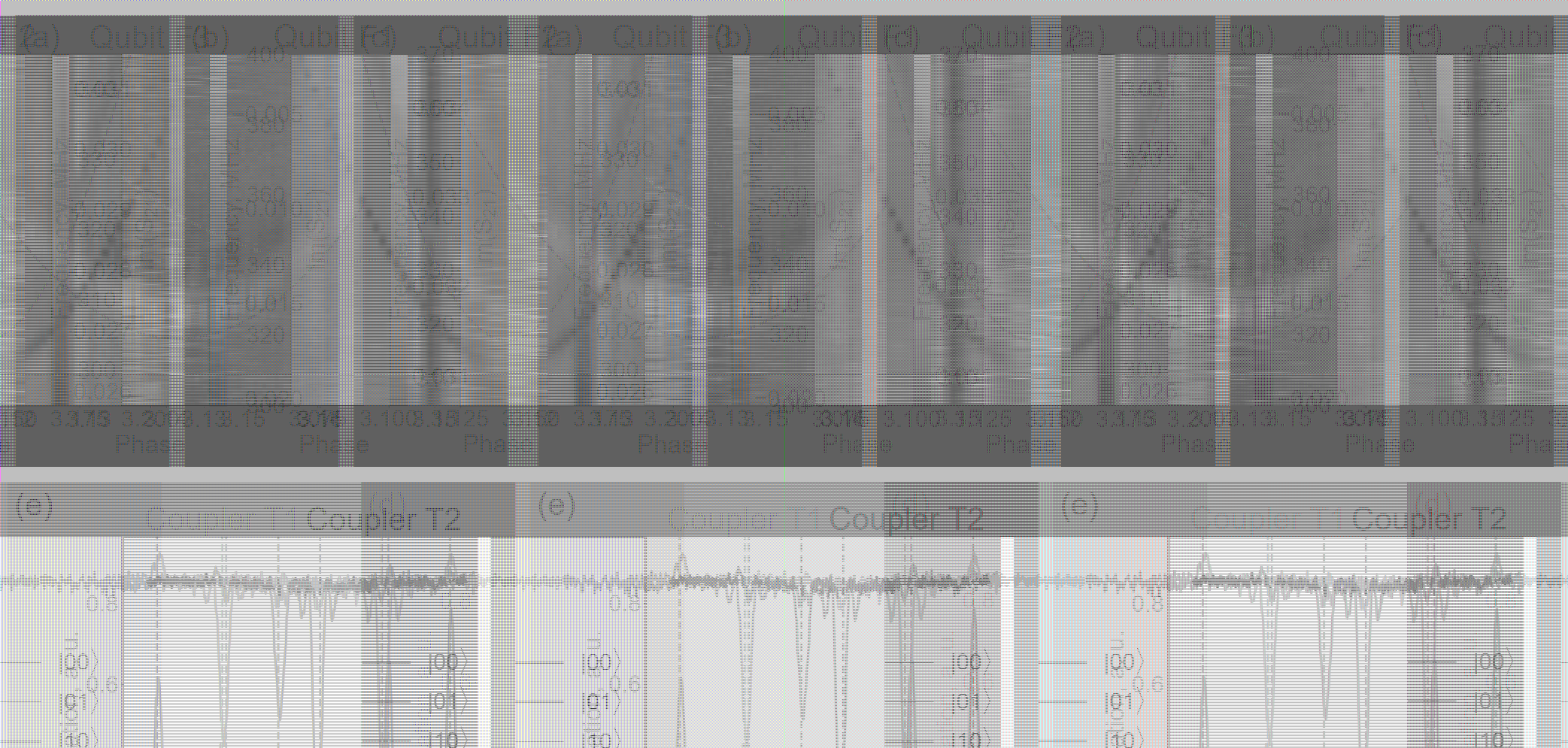}
    \caption{Measured qubits' spectra. (a -- c) Results of two-tone spectroscopy of the 0–1 transitions of fluxoniums F1–-F3 versus the external phase, defined as the ratio of the external flux to the flux quantum. (d, e) Results of the Rabi-type pulsed spectroscopy of the 0–1 transitions of transmon couplers T1 and T2 for different computational states of the neighboring fluxoniums. The dashed lines show the frequencies obtained from the fitting parameters.}
    \label{fig:spectra}
\end{figure*}

The effective Hamiltonian of the three-fluxonium segment, comprising three fluxonium qubits and two transmon couplers, whose electric circuit shown in Fig.~\ref{fig:sch}, reads
\begin{equation} \label{eff_ham}
    \hat{H} = \sum_{i = 1}^3 \hat{H}_{Fi} + \sum_{i = 1}^2\hat{H}_{Ti} + \frac{1}{2}\sum\limits_{i,j}g_{ij}\hat{n}_i\hat{n}_j,
\end{equation}
where $\hat{H}_{Fi}$ and $\hat{H}_{Ti}$ are the Hamiltonians of the individual fluxonium and transmon modes, respectively. The coefficients $g_{ij}=g_{ji}$ describe capacitive interactions between the modes, with the indices $i$ and $j$ running over all five modes.

The Hamiltonian of the $i$-th fluxonium is given by
\begin{equation} \label{fluxonium_ham}
\hat{H}_{Fi}
=
4E_C^{Fi} \hat{n}_{Fi}^2
-
E_J^{Fi}\cos(\varphi_{Fi}-\varphi_{Fi}^{\mathrm{ext}})
+
\frac{1}{2}E_L^{Fi} \varphi_{Fi}^2,
\end{equation}
while that of the $i$-th transmon reads
\begin{equation}
\hat{H}_{Ti}
=
4E_C^{Ti} \hat{n}_{Ti}^2 - E_{J}^{Ti}\cos\varphi_{Ti},
\end{equation}
where $E_C$, $E_J$, and $E_L$ denote the charging, Josephson, and inductive energies, respectively.

The circuit parameters are extracted from two sets of spectroscopic measurements. The first set consists of two-tone spectra of the individual fluxoniums measured around half a flux quantum. The second set comprises the hybridized spectra of the transmon couplers, acquired using Rabi-type pulsed spectroscopy with the adjacent fluxoniums prepared in different computational states. Both sets of measured transition frequencies are fitted simultaneously using the full Hamiltonian in Eq.~(\ref{eff_ham}), with the individual mode parameters and interaction coefficients treated as fitting parameters.

For numerical diagonalization of the full Hamiltonian, each mode is first diagonalized independently. The full Hamiltonian is then constructed in a truncated product basis comprising the five lowest energy levels of each fluxonium and the three lowest energy levels of each transmon. The extracted parameters of the individual modes are summarized in Table~\ref{tab:spec_params}.

\begin{table}[h]
\centering
\caption{\textbf{Device parameters.}
Charging, Josephson, and inductive energies extracted from spectroscopic measurements. F1--F3 denote fluxonium qubits and T1, T2 denotes the transmon couplers.}
\label{tab:spec_params}
\begin{tabular*}{\columnwidth}{@{\extracolsep{\fill}}lccccc@{}}
\hline
 & F1 & F2 & F3 & T1 & T2 \\
\hline
$E_C/h$ (GHz)             &  1.20   & 1.20    &  1.20    & 0.19 & 0.19 \\
$E_J/h$ (GHz)                  & 5.81    & 5.81    & 6.23    & 43.7 & 22.2 \\
$E_L/h$ (GHz)        & 0.96  & 0.97  & 1.10  & -- & --\\
\hline
\end{tabular*}
\end{table}

The nonzero interaction coefficients extracted from the fit are
\begin{equation} \label{Ec_matrix}
\begin{aligned}
g_{\mathrm{F1,T1}}/h = g_{\mathrm{F2,T2}}/h &= -192~\mathrm{MHz},\\
g_{\mathrm{F2,T1}}/h = g_{\mathrm{F3,T2}}/h &= 192~\mathrm{MHz},\\
g_{\mathrm{F1,F2}}/h &= 72~\mathrm{MHz},\\
g_{\mathrm{F2,F3}}/h &= -80~\mathrm{MHz},\\
g_{\mathrm{T1,T2}}/h &= 48~\mathrm{MHz}.
\end{aligned}
\end{equation}
All other pairwise interaction coefficients are negligible within the accuracy of the fitting procedure.


\section{Fidelity estimation}

We estimate the coherence limit for the execution of CZ gates on overlapping qubit pairs by accounting for energy relaxation and pure dephasing of the three fluxoniums. Following Ref.~\cite{pedersen2007fidelity}, the implemented quantum operation is described by a completely positive trace-preserving (CPTP) map

\begin{equation}
\mathcal{G}(\rho)=\sum_k G_k \rho G_k^\dagger,
\end{equation}
where $\{G_k\}$ are the Kraus operators satisfying the completeness relation

\begin{equation}
\sum_k G_k^\dagger G_k=I.
\end{equation}

The average gate fidelity with respect to the target unitary operation $U_0$ is given by

\begin{equation}
\label{AverFidelity}
F=
\frac{1}{d(d+1)}
\left[
\mathrm{Tr}
\left(
\sum_k M_k^\dagger M_k
\right)
+
\sum_k
\left|
\mathrm{Tr}(M_k)
\right|^2
\right],
\end{equation}
where $M_k=P U_0^\dagger G_k P^T$, $P$ denotes the projector onto the computational subspace, and $d$ is the dimension of this subspace.

Assuming independent Markovian relaxation and pure dephasing of the fluxonium computational states and a total operation duration $\tau$ much shorter than the corresponding coherence times, Eq.~(\ref{AverFidelity}) yields the following expression for the coherence-limited fidelity:

\begin{equation}
\label{3Q_fidelity}
F_{\text{3Q}} = 1 - \frac{4\tau}{9}
\sum_{i = 1,2,3}
\left(
\frac{1}{T_{1,i}} + \frac{1}{T_{\varphi,i}}
\right),
\end{equation}
where $T_{1,i}$ and $T_{\varphi,i}$ denote the energy relaxation and pure dephasing times of the $i$-th qubit.

\begin{table}[t]
\centering
\caption{Gate fidelities and qubit coherence times.
The upper block compares the experimental XEB fidelities with the coherence limits calculated using Eq.~(\ref{3Q_fidelity}) for the sequential and simultaneous implementations of CZ gates, with a constituent-pulse duration of 80~ns.
The lower block lists the relaxation time $T_1$ and coherence time $T_2^{\mathrm{echo}}$ for qubits F1, F2, and F3.}
\label{tab:CZZ_fidelity}
\begin{tabular*}{\linewidth}{@{\extracolsep{\fill}}lccc@{}}
\toprule
 & \makecell{Sequential\\CZs} & \makecell{Simultaneous\\CZs} & \\
\midrule
XEB fidelity (\%)
    & 98.35(8) & 99.07(6) & \\
Coherence limit (\%)
    & 98.4(1)  & 99.17(8) & \\
\bottomrule
\end{tabular*}\\[2pt]
\begin{tabular*}{\linewidth}{@{\extracolsep{\fill}}lccc@{}}
\midrule
 & F1 & F2 & F3 \\
\midrule
$T_1$ ($\mu$s) & 37(6) & 27(4) & 26(5)\\
$T_2^{\text{echo}}$ ($\mu$s) & 29(5) & 17(2) & 12(2)\\
\bottomrule
\end{tabular*}
\end{table}

The coherence limits shown in Fig.~\ref{results} are calculated using Eq.~(\ref{3Q_fidelity}) and the coherence times listed in Table~\ref{tab:CZZ_fidelity}. The table also compares the calculated and XEB fidelities for the optimal sequential and simultaneous implementations. Their agreement within the experimental uncertainty indicates that the coherence limit is reached for simultaneous CZ gates with a duration of 80~ns.

\section{Experimental setup}

\label{sec:experimental_setup}
\begin{figure}[!htbp]
    \centering
    \includegraphics[width=\linewidth]{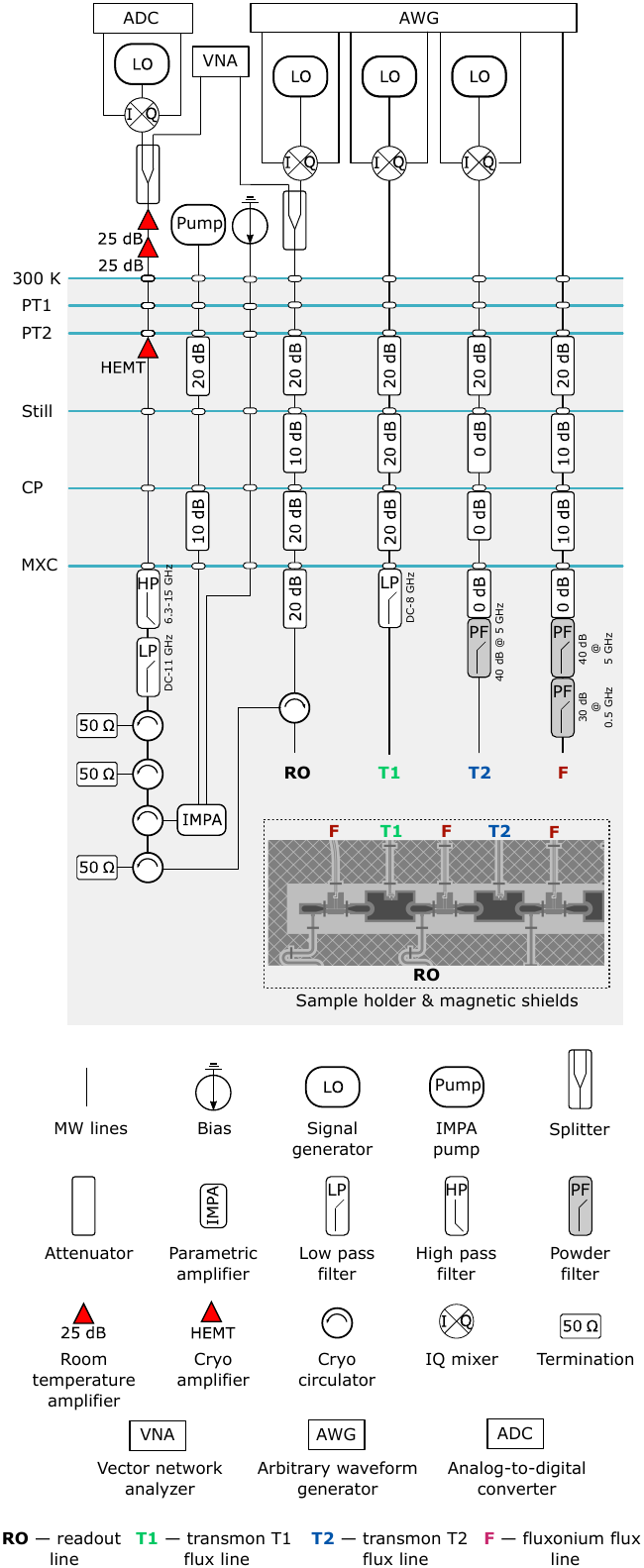}
    \caption{Schematic of the room-temperature electronics and cryogenic wiring used for measurement.}
    \label{fig:experimental_setup}
\end{figure}

Figure~\ref{fig:experimental_setup} shows a schematic of the  experimental setup. The measurements are carried out in a dilution refrigerator at a base temperature of 10~mK. The device is mounted at the mixing-chamber stage and protected from external magnetic fields by superconducting and cryopermalloy shields.The input lines are equipped with cryogenic attenuators and filters to suppress thermal noise.

Control and readout pulses are generated by an arbitrary waveform generator (AWG). The fluxonium control signals are generated directly, while the coupler-control and readout signals are up-converted using using IQ mixers. DC bias currents are applied through the flux-control lines to set the operating points of the fluxonium qubits and transmon couplers.

The readout signal reflected from the device is amplified by an impedance-matched parametric amplifier (IMPA) at the mixing-chamber stage, followed by a high-electron-mobility transistor (HEMT) amplifier at the 4~K stage and additional room-temperature amplifiers. Cryogenic circulators and microwave filters suppress noise propagating from the amplification chain toward the device. A vector network analyzer (VNA) is used for spectroscopy. For single-shot readout, the amplified signal is down-converted using an IQ mixer and digitized by analog-to-digital converter (ADC).

\newpage
\bibliography{main}

@article{fan2025calibrating,
    author = {Fan, Daojin and Liu, Guoding and Li, Shaowei and
              Gong, Ming and Wu, Dachao and Zhang, Yiming and
              Zha, Chen and Chen, Fusheng and Cao, Sirui and
              Ye, Yangsen and Zhu, Qingling and Ying, Chong and
              Guo, Shaojun and Qian, Haoran and Wu, Yulin and
              Deng, Hui and Wu, Gang and Peng, Cheng-Zhi and
              Ma, Xiongfeng and Zhu, Xiaobo and Pan, Jian-Wei},
    title = {Calibrating quantum gates up to 52 qubits in a superconducting processor},
    journal = {npj Quantum Information},
    volume = {11},
    pages = {33},
    year = {2025},
    doi = {10.1038/s41534-025-00983-5}
}

@article{kim2023evidence,
    author = {Kim, Youngseok and Eddins, Andrew and Anand, Sajant and
              Wei, Ken Xuan and van den Berg, Ewout and
              Rosenblatt, Sami and Nayfeh, Hasan and Wu, Yantao and
              Zaletel, Michael and Temme, Kristan and Kandala, Abhinav},
    title = {Evidence for the utility of quantum computing before fault tolerance},
    journal = {Nature},
    volume = {618},
    pages = {500--505},
    year = {2023},
    doi = {10.1038/s41586-023-06096-3}
}

@article{itoko2024parity,
    author = {Itoko, Toshinari and Malekakhlagh, Moein and
              Kanazawa, Naoki and Takita, Maika},
    title = {Three-qubit parity gate via simultaneous cross-resonance drives},
    journal = {Physical Review Applied},
    volume = {21},
    pages = {034018},
    year = {2024},
    doi = {10.1103/PhysRevApplied.21.034018}
}

@article{pratapsi2024native,
    author = {Pratapsi, Sagar Silva and Cruz, Diogo and
              Andr{\'e}, Paulo},
    title = {Native multi-qubit gates in transmon qubits via synchronous driving},
    journal = {Scientific Reports},
    volume = {14},
    pages = {26042},
    year = {2024},
    doi = {10.1038/s41598-024-76396-9}
}

@article{PhysRevX.10.011022,
  title = {Topological and Subsystem Codes on Low-Degree Graphs with Flag Qubits},
  author = {Chamberland, Christopher and Zhu, Guanyu and Yoder, Theodore J. and Hertzberg, Jared B. and Cross, Andrew W.},
  journal = {Phys. Rev. X},
  volume = {10},
  issue = {1},
  pages = {011022},
  numpages = {19},
  year = {2020},
  month = {Jan},
  publisher = {American Physical Society},
  doi = {10.1103/PhysRevX.10.011022},
  url = {https://link.aps.org/doi/10.1103/PhysRevX.10.011022}
}

@article{PhysRevLett.128.110504,
  title = {Calibrated Decoders for Experimental Quantum Error Correction},
  author = {Chen, Edward H. and Yoder, Theodore J. and Kim, Youngseok and Sundaresan, Neereja and Srinivasan, Srikanth and Li, Muyuan and C{\'o}rcoles, Antonio D. and Cross, Andrew W. and Takita, Maika},
  journal = {Phys. Rev. Lett.},
  volume = {128},
  issue = {11},
  pages = {110504},
  numpages = {7},
  year = {2022},
  month = {Mar},
  publisher = {American Physical Society},
  doi = {10.1103/PhysRevLett.128.110504},
  url = {https://link.aps.org/doi/10.1103/PhysRevLett.128.110504}
}

@article{Sundaresan2023,
  author  = {Sundaresan, Neereja and Yoder, Theodore J. and Kim, Youngseok and Li, Muyuan and Chen, Edward H. and Harper, Grace and Thorbeck, Ted and Cross, Andrew W. and C{\'o}rcoles, Antonio D. and Gambetta, John M.},
  title   = {Demonstrating multi-round subsystem quantum error correction using matching and maximum likelihood decoders},
  journal = {Nature Communications},
  volume  = {14},
  number  = {1},
  pages   = {2852},
  year    = {2023},
  doi     = {10.1038/s41467-023-38247-5},
  url     = {https://doi.org/10.1038/s41467-023-38247-5}
}

@article{pedersen2007fidelity,
  title={Fidelity of quantum operations},
  author={Pedersen, Line Hjortsh{\o}j and M{\o}ller, Niels Martin and M{\o}lmer, Klaus},
  journal={Physics Letters A},
  volume={367},
  number={1-2},
  pages={47--51},
  year={2007},
  publisher={Elsevier},
  DOI={10.1016/j.physleta.2007.02.069},
}

@article{krinner2022surface,
title = {Realizing Repeated Quantum Error Correction in a Distance-Three Surface Code},
author = {Krinner, Sebastian and Lacroix, Nathan and Remm, Ants and Paolo, Agustin and Genois, Elie and Leroux, Catherine and Hellings, Christoph and Lazar, Stefania and Swiadek, Francois and Herrmann, Johannes and Norris, Graham and Andersen, Christian and Müller, Markus and Blais, Alexandre and Eichler, Christopher and Wallraff, Andreas},
journal = {Nature},
volume = {605},
pages = {669-674},
year = {2022},
month = {May},
doi = {10.1038/s41586-022-04566-8}
}

@article{huai2024parity,
	title={Fast joint parity measurement via collective interactions induced by stimulated emission},
	volume={15},
	ISSN={2041-1723},
	DOI={10.1038/s41467-024-47379-1},
	number={3045},
	journal={Nature Communications},
	publisher={Springer Science and Business Media LLC},
	author={Huai, Sainan and Bu, Kunliang and Gu, Xiu and Zhang, Zhenxing and An, Shuoming and Yang, Xiaopei and Li, Yuan and Cai, Tianqi and Zheng, Yicong},
	year={2024}}

@article{gu2021fast,
  title = {Fast Multiqubit Gates through Simultaneous Two-Qubit Gates},
  author = {Gu, Xiu and Fern{\'a}ndez-Pend{\'a}s, Jorge and Vikst{\aa{}}l, Pontus and Abad, Tahereh and Warren, Christopher and Bengtsson, Andreas and Tancredi, Giovanna and Shumeiko, Vitaly and Bylander, Jonas and Johansson, G{\"o}ran and Kockum, Anton Frisk},
  journal = {PRX Quantum},
  volume = {2},
  issue = {4},
  pages = {040348},
  numpages = {28},
  year = {2021},
  month = {Dec},
  publisher = {American Physical Society},
  doi = {10.1103/PRXQuantum.2.040348},
  url = {https://link.aps.org/doi/10.1103/PRXQuantum.2.040348}
}

@article{PhysRevB.74.140504,
  title = {Microwave-induced coupling of superconducting qubits},
  author = {Paraoanu, G. S.},
  journal = {Phys. Rev. B},
  volume = {74},
  issue = {14},
  pages = {140504(R)},
  numpages = {4},
  year = {2006},
  month = {Oct},
  publisher = {American Physical Society},
  doi = {10.1103/PhysRevB.74.140504},
  url = {https://link.aps.org/doi/10.1103/PhysRevB.74.140504}
}

@article{PhysRevB.81.134507,
  title = {Fully microwave-tunable universal gates in superconducting qubits with linear couplings and fixed transition frequencies},
  author = {Rigetti, Chad and Devoret, Michel},
  journal = {Phys. Rev. B},
  volume = {81},
  issue = {13},
  pages = {134507},
  numpages = {7},
  year = {2010},
  month = {Apr},
  publisher = {American Physical Society},
  doi = {10.1103/PhysRevB.81.134507},
  url = {https://link.aps.org/doi/10.1103/PhysRevB.81.134507}
}

@article{PhysRevA.100.012301,
  title = {Operation and intrinsic error budget of a two-qubit cross-resonance gate},
  author = {Tripathi, Vinay and Khezri, Mostafa and Korotkov, Alexander N.},
  journal = {Phys. Rev. A},
  volume = {100},
  issue = {1},
  pages = {012301},
  numpages = {21},
  year = {2019},
  month = {Jul},
  publisher = {American Physical Society},
  doi = {10.1103/PhysRevA.100.012301},
  url = {https://link.aps.org/doi/10.1103/PhysRevA.100.012301}
}

@article{kim2022high,
  title={High-fidelity three-qubit i Toffoli gate for fixed-frequency superconducting qubits},
  author={Kim, Yosep and Morvan, Alexis and Nguyen, Long B and Naik, Ravi K and J{\"u}nger, Christian and Chen, Larry and Kreikebaum, John Mark and Santiago, David I and Siddiqi, Irfan},
  journal={Nature physics},
  volume={18},
  number={7},
  pages={783--788},
  year={2022},
  publisher={Nature Publishing Group UK London}
}

@article{warren2023extensive,
  title={Extensive characterization and implementation of a family of three-qubit gates at the coherence limit},
  author={Warren, Christopher W and Fern{\'a}ndez-Pend{\'a}s, Jorge and Ahmed, Shahnawaz and Abad, Tahereh and Bengtsson, Andreas and Bizn{\'a}rov{\'a}, Janka and Debnath, Kamanasish and Gu, Xiu and Kri{\v{z}}an, Christian and Osman, Amr and others},
  journal={npj Quantum Information},
  volume={9},
  number={1},
  pages={44},
  year={2023},
  publisher={Nature Publishing Group UK London}
}

@article{kugut2025interaction,
  title={Interaction-Resilient Scalable Fluxonium Architecture with All-Microwave Gates},
  author={Kugut, Andrei A and Mazhorin, Grigoriy S and Simakov, Ilya A},
  journal={arXiv preprint arXiv:2512.21189},
  year={2025}
}

@article{zhan2026scalable,
  title={Scalable Fluxonium Quantum Processors via Tunable-Coupler Architecture},
  author={Zhan, Ze and Li, Zishuo and Wang, Fei and Lan, Wangwei and Pan, Xianchuang and Xiang, Liang and Dou, Xu and Gao, Ran and Gong, Guicheng and Guo, Yanbo and others},
  journal={arXiv preprint arXiv:2604.13363},
  year={2026}
}

@article{manucharyan2009fluxonium,
  title={Fluxonium: Single cooper-pair circuit free of charge offsets},
  author={Manucharyan, Vladimir E and Koch, Jens and Glazman, Leonid I and Devoret, Michel H},
  journal={Science},
  volume={326},
  number={5949},
  pages={113--116},
  year={2009},
  publisher={American Association for the Advancement of Science}
}

@article{Arute_2019,
	title={Quantum supremacy using a programmable superconducting processor},
	volume={574},
	ISSN={1476-4687},
	DOI={10.1038/s41586-019-1666-5},
	number={7779},
	journal={Nature},
	publisher={Springer Science and Business Media LLC},
	author={Arute, Frank and Arya, Kunal and Babbush, Ryan and Bacon, Dave and Bardin, Joseph C. and Barends, Rami and Biswas, Rupak and Boixo, Sergio and Brandao, Fernando G. S. L. and Buell, David A. and others},
	year={2019}, pages={505–510} }

@article{moskalenko2022cz,
author = {Moskalenko, Ilya and Simakov, Ilya and Abramov, Nikolay and Grigorev, Alexander and Moskalev, Dmitry and Soloveva, Anastasia and Smirnov, Nikita and Zikiy, Evgeniy and Rodionov, Ilya and Besedin, Ilya},
year = {2022},
month = {11},
pages = {},
title = {High fidelity two-qubit gates on fluxoniums using a tunable coupler},
volume = {8},
journal = {npj Quantum Information},
doi = {10.1038/s41534-022-00644-x}
}

@article{simakov2023coupler,
  title = {Coupler Microwave-Activated Controlled-Phase Gate on Fluxonium Qubits},
  author = {Simakov, Ilya A. and Mazhorin, Grigoriy S. and Moskalenko, Ilya N. and Abramov, Nikolay N. and Grigorev, Alexander A. and Moskalev, Dmitry O. and Pishchimova, Anastasiya A. and Smirnov, Nikita S. and Zikiy, Evgeniy V. and Rodionov, Ilya A. and Besedin, Ilya S.},
  journal = {PRX Quantum},
  volume = {4},
  issue = {4},
  pages = {040321},
  numpages = {11},
  year = {2023},
  month = {Nov},
  publisher = {American Physical Society},
  doi = {10.1103/PRXQuantum.4.040321},
  url = {https://link.aps.org/doi/10.1103/PRXQuantum.4.040321}
}

@misc{simakov2026decay,
  title={Interleaved Benchmarking with Single-Qubit References},
      author={Ilya A. Simakov and Arina V. Zotova and Tatyana A. Chudakova and Alena S. Kazmina and Artyom M. Polyanskiy and Nikolay N. Abramov and Mikhail A. Tarkhov and Alexander M. Mumlyakov and Igor V. Trofimov and Nikita Yu. Rudenko and Maxim V. Chichkov and Vladimir I. Chichkov and Grigoriy S. Mazhorin},
      year={2026},
      eprint={2603.05422},
      archivePrefix={arXiv},
      primaryClass={quant-ph},
}

@article{FTF_MIT,
  title = {High-Fidelity, Frequency-Flexible Two-Qubit Fluxonium Gates with a Transmon Coupler},
  author = {Ding, Leon and Hays, Max and Sung, Youngkyu and Kannan, Bharath and An, Junyoung and Di Paolo, Agustin and Karamlou, Amir H. and Hazard, Thomas M. and Azar, Kate and Kim, David K. and others},
  journal = {Phys. Rev. X},
  volume = {13},
  issue = {3},
  pages = {031035},
  numpages = {24},
  year = {2023},
  month = {Sep},
  publisher = {American Physical Society},
  doi = {10.1103/PhysRevX.13.031035},
  url = {https://link.aps.org/doi/10.1103/PhysRevX.13.031035}
}

@article{Greenberger1990,
    author = {Greenberger, Daniel M. and Horne, Michael A. and Shimony, Abner and Zeilinger, Anton},
    title = {Bell’s theorem without inequalities},
    journal = {American Journal of Physics},
    volume = {58},
    number = {12},
    pages = {1131-1143},
    year = {1990},
    month = {12},
    issn = {0002-9505},
    doi = {10.1119/1.16243}}

@article{Shor1995,
  author  = {P. W. Shor},
  title   = {Scheme for reducing decoherence in quantum computer memory},
  journal = {Phys. Rev. A},
  volume  = {52},
  pages   = {R2493},
  year    = {1995},
  doi     = {10.1103/PhysRevA.52.R2493}
}

@article{Terhal2015,
  author  = {B. M. Terhal},
  title   = {Quantum error correction for quantum memories},
  journal = {Rev. Mod. Phys.},
  volume  = {87},
  pages   = {307},
  year    = {2015},
  doi     = {10.1103/RevModPhys.87.307}
}

@article{DiCarlo2010,
  author  = {L. DiCarlo and M. D. Reed and L. Sun and B. R. Johnson and J. M. Chow and J. M. Gambetta and L. Frunzio and S. M. Girvin and M. H. Devoret and R. J. Schoelkopf},
  title   = {Preparation and measurement of three-qubit entanglement in a superconducting circuit},
  journal = {Nature},
  volume  = {467},
  pages   = {574},
  year    = {2010},
  doi     = {10.1038/nature09416}
}

@article{Neeley2010,
  author  = {M. Neeley and R. C. Bialczak and M. Lenander and E. Lucero and M. Mariantoni and A. D. O'Connell and D. Sank and H. Wang and M. Weides and J. Wenner and Y. Yin and T. Yamamoto and A. N. Cleland and J. M. Martinis},
  title   = {Generation of three-qubit entangled states using superconducting phase qubits},
  journal = {Nature},
  volume  = {467},
  pages   = {570},
  year    = {2010},
  doi     = {10.1038/nature09418}
}

@article{Hein2004,
  author  = {Hein, M. and Eisert, J. and Briegel, H. J.},
  title   = {Multiparty Entanglement in Graph States},
  journal = {Phys. Rev. A},
  volume  = {69},
  pages   = {062311},
  year    = {2004},
  doi     = {10.1103/PhysRevA.69.062311}
}

@article{Raussendorf2001,
  author  = {Raussendorf, Robert and Briegel, Hans J.},
  title   = {A One-Way Quantum Computer},
  journal = {Phys. Rev. Lett.},
  volume  = {86},
  pages   = {5188},
  year    = {2001},
  doi     = {10.1103/PhysRevLett.86.5188}
}

@article{Bluvstein2022,
  author  = {Bluvstein, Dolev and Levine, Harry and Semeghini, Giulia and Wang, Tout T. and Ebadi, Sepehr and Kalinowski, Marcin and Keesling, Alexander and Maskara, Nishad and Pichler, Hannes and Greiner, Markus and Vuleti{\'c}, Vladan and Lukin, Mikhail D.},
  title   = {A Quantum Processor Based on Coherent Transport of Entangled Atom Arrays},
  journal = {Nature},
  volume  = {604},
  number  = {7906},
  pages   = {451--456},
  year    = {2022},
  doi     = {10.1038/s41586-022-04592-6}
}

@article{Ustun2024,
  author  = {Ust{\"u}n, G{\"o}zde and Morello, Andrea and Devitt, Simon},
  title   = {Single-Step Parity Check Gate Set for Quantum Error Correction},
  journal = {Quantum Sci. Technol.},
  volume  = {9},
  number  = {3},
  pages   = {035037},
  year    = {2024},
  doi     = {10.1088/2058-9565/ad473c}
}

@article{Zhu2023PairwiseParallel,
  author  = {Zhu, Yingyue and Green, Alaina M. and Nguyen, Nhung H. and
             Huerta Alderete, Cinthia and Mossman, Elijah and Linke, Norbert M.},
  title   = {Pairwise-Parallel Entangling Gates on Orthogonal Modes in a Trapped-Ion Chain},
  journal = {Adv. Quantum Technol.},
  volume  = {6},
  number  = {11},
  pages   = {2300056},
  year    = {2023},
  doi     = {10.1002/qute.202300056}
}

@article{Pecorari2025LowDepthQEC,
  author  = {Pecorari, Laura and Jandura, Sven and Pupillo, Guido},
  title   = {Low-Depth Quantum Error Correction via Three-Qubit Gates in Rydberg Atom Arrays},
  journal = {Phys. Rev. Lett.},
  volume  = {135},
  pages   = {240602},
  year    = {2025},
  doi     = {10.1103/yj1m-wj7f}
}

@article{schirk2026high,
  title={High-fidelity entangled states in a connectivity-four fluxonium quantum processor},
  author={Schirk, J and Bruckmoser, N and Taubenberger, SM and Wallner, F and Glaser, NJ and Zetzl, M and Huang, L and Tsitsilin, I and Werninghaus, M and S{\"o}dergren, L and others},
  journal={arXiv preprint arXiv:2608.25503},
  year={2026}
}

@article{PhysRevLett.108.170401,
  title = {Geometric Phase and Nonadiabatic Effects in an Electronic Harmonic Oscillator},
  author = {Pechal, M. and Berger, S. and Abdumalikov, A. A. and Fink, J. M. and Mlynek, J. A. and Steffen, L. and Wallraff, A. and Filipp, S.},
  journal = {Phys. Rev. Lett.},
  volume = {108},
  issue = {17},
  pages = {170401},
  numpages = {5},
  year = {2012},
  month = {Apr},
  publisher = {American Physical Society},
  doi = {10.1103/PhysRevLett.108.170401},
  url = {https://link.aps.org/doi/10.1103/PhysRevLett.108.170401}
}

@article{zhao_scalable_2026,
  title = {Scalable fluxonium-qubit architecture with tunable interactions between noncomputational levels},
  author = {Zhao, Peng and Zhao, Guming and Li, Shaowei and Zha, Chen and Gong, Ming},
  journal = {Phys. Rev. Appl.},
  volume = {25},
  issue = {4},
  pages = {044072},
  numpages = {26},
  year = {2026},
  month = {Apr},
  publisher = {American Physical Society},
  doi = {10.1103/mfjl-5rk6},
  url = {https://link.aps.org/doi/10.1103/mfjl-5rk6}
}

@article{Foxen_2020,
  title = {Demonstrating a Continuous Set of Two-Qubit Gates for Near-Term Quantum Algorithms},
  author = {Foxen, B. and Neill, C. and Dunsworth, A. and Roushan, P. and Chiaro, B. and Megrant, A. and Kelly, J. and Chen, Zijun and Satzinger, K. and Barends, R. and Arute, F. and others},
  collaboration = {Google AI Quantum},
  journal = {Phys. Rev. Lett.},
  volume = {125},
  issue = {12},
  pages = {120504},
  numpages = {6},
  year = {2020},
  month = {Sep},
  publisher = {American Physical Society},
  doi = {10.1103/PhysRevLett.125.120504},
}
\end{document}